\documentclass[11pt,a4paper]{article}

\usepackage[a4paper,margin=1in]{geometry}
\usepackage[T1]{fontenc}
\usepackage[utf8]{inputenc}
\usepackage{lmodern}
\usepackage{microtype}
\usepackage{amsmath,amssymb}
\usepackage{booktabs}
\usepackage{tabularx}
\usepackage{array}
\usepackage{multirow}
\usepackage{graphicx}
\graphicspath{{oran_paper_figures/}}
\usepackage{float}
\usepackage{caption}
\usepackage{subcaption}
\usepackage{enumitem}
\usepackage{xcolor}
\usepackage{url}
\usepackage{hyperref}
\usepackage[numbers,sort&compress]{natbib}

\hypersetup{
  pdftitle={Benchmarking the Maturity of Large Language Models for O-RAN},
  pdfauthor={Adhyadesh Dahal; Awiskar Pokhrel},
  pdfsubject={O-RAN LLM benchmark for knowledge, network-state interpretation, and intent-driven control},
  pdfkeywords={O-RAN, large language models, 5G NR, network diagnosis, intent-based control},
  colorlinks=true,
  linkcolor=blue!45!black,
  citecolor=blue!45!black,
  urlcolor=blue!45!black
}
\setlist{nosep,leftmargin=*}

\title{\textbf{Benchmarking the Maturity of Large Language Models for O-RAN:}\\
Knowledge, Network-State Interpretation, and Intent-Driven Control with Simulator-Verified Scoring}

\author{Adhyadesh Dahal \and Awiskar Pokhrel}
\date{}

\begin{document}
\maketitle

\begin{abstract}
Large language models (LLMs) are increasingly being considered for network analytics and automation in Open Radio Access Networks (O-RAN). However, answering domain questions does not necessarily demonstrate the ability to interpret simulator-generated network measurements or make configuration decisions that improve network performance. This paper presents a three-level benchmark for evaluating these increasingly operational capabilities. Level 0 (L0) measures O-RAN knowledge using 450 multiple-choice questions from ORANBench. Level 1 (L1) evaluates network-state interpretation using 600 per-user-equipment (UE) measurement reports generated with ns-3 and 5G-LENA, covering five network conditions under a balanced factorial design. Level 2 (L2) evaluates intent-driven control on 240 tasks: a model receives a measurement report, a current configuration, and an operator intent, then proposes changes to a constrained set of network-control parameters. Each L2 proposal is validated and re-simulated; it is successful only when the requested intent is achieved without violating a protection constraint for the other network slice. The evaluation includes quantized local models and a separate set of frontier-model reference runs. Across the evaluated local models, the best results are 76.44\% accuracy on L0 (Qwen2.5-7B-ORANSight), 48.3\% balanced accuracy on L1 (Phi-4 14B), and 40.0\% intent success on L2 (Qwen2.5-7B). A KPI-based decision-tree reference reaches 98.83\% balanced accuracy on L1, while the expected success of a uniformly random feasible-search candidate on L2 is 11.9\%. Separate frontier-model command-line runs reached 97.2\% on L1 and 81.3\% on L2. These one-run supplementary results used different harnesses and less controllable inference settings and are not directly comparable to the local-model tier. The results show a substantial gap between domain knowledge and reliable operational decision-making, and demonstrate the importance of simulator-verified evaluation, output validation, and controlled inference settings.
\end{abstract}

\noindent\textbf{Keywords:} O-RAN, large language models, 5G NR, network diagnosis, intent-based control, ns-3, 5G-LENA, benchmarking.

\section{Introduction}
Open Radio Access Network (O-RAN) architectures aim to make radio access networks more open, programmable, and intelligent, with open interfaces and RAN Intelligent Controllers supporting data-driven monitoring and control applications \citep{oranarchitecture,oranlearning}. Recent work has explored LLMs for radio-resource management, RAN control, and translating operator intents into network configuration \citep{llmxapp,intentllm,llmhric}. LLMs may help operators interpret telemetry, explain network conditions, and translate high-level service objectives into configuration changes. These possibilities are promising, but the capabilities required for operational network control are more demanding than the ability to answer questions about telecom terminology or standards.

A model that knows what congestion means may still fail to identify congestion from measurements. Similarly, a model that correctly identifies a coverage problem may not know which configuration change will improve coverage while preserving the performance of another service. Existing telecom knowledge benchmarks provide useful measures of domain knowledge, but do not by themselves establish operational diagnosis or control capability \citep{oranbench,teleqna,telecomsurvey}.

This work addresses this gap with a benchmark that evaluates three increasingly operational capabilities:
\begin{enumerate}
  \item \textbf{Knowledge (L0):} answering O-RAN knowledge questions.
  \item \textbf{Network-state interpretation (L1):} identifying a network condition from per-UE measurement reports.
  \item \textbf{Intent-driven control (L2):} proposing configuration changes that satisfy an operator objective without harming a protected traffic slice.
\end{enumerate}

The central feature of L2 is that model-generated proposals are not judged only by textual plausibility. The proposed configuration is applied to the same simulated environment and evaluated using the resulting network measurements, following the broader principle of evaluating intent-based networking against explicit service objectives \citep{ibn,rfc9315}.

\subsection{Research questions}
The study is organized around the following questions:
\begin{itemize}
  \item \textbf{RQ1:} How well do local LLMs perform across O-RAN knowledge, network-state interpretation, and intent-driven control?
  \item \textbf{RQ2:} Do telecom- or O-RAN-adapted models consistently outperform their corresponding general-purpose base models?
  \item \textbf{RQ3:} How does simulator-based, outcome-oriented evaluation change the assessment of LLM capability compared with answer-only evaluation?
  \item \textbf{RQ4:} How sensitive are model outputs to prompt wording and inference configuration?
\end{itemize}

\subsection{Contributions}
The main contributions are:
\begin{itemize}
  \item A three-level benchmark connecting O-RAN knowledge, telemetry interpretation, and configuration decision-making.
  \item A simulator-generated L1 dataset with 600 balanced items and controls intended to reduce label leakage from scenario metadata.
  \item An L2 dataset of 240 feasibility-screened tasks, where each proposed configuration is re-simulated and scored against both an operator intent and a no-harm constraint.
  \item A paired evaluation of local base models and domain-adapted variants under a common serving and decoding protocol, supplemented by frontier-model reference runs.
  \item An analysis of failure modes, including invalid configuration proposals and sensitivity to prompt wording and inference backend.
\end{itemize}

\section{Background and Related Work}
\subsection{O-RAN and intelligent control}
O-RAN introduces open interfaces and programmable control functions that support applications for network monitoring and optimization. Its architecture includes RAN Intelligent Controllers (RICs), commonly discussed in terms of Non-Real-Time and Near-Real-Time control functions \citep{oranarchitecture,oranlearning}. Prior work has explored LLMs for radio-resource management and xApp control \citep{llmxapp,llmhric}, while other work studies intent-based RAN management \citep{intentllm}. The present benchmark also draws on the distinction between the E2SM-KPM measurement model and higher-level control functions; the KPM specification defines measurement-reporting service-model concepts used by near-real-time RIC applications \citep{e2kpm}. Knowledge benchmarks, telemetry diagnosis, and control tasks measure different capabilities and should not be treated as interchangeable.

\subsection{LLM evaluation for networking}
Existing telecom benchmarks include O-RAN knowledge questions and broader telecommunications question-answering datasets \citep{oranbench,teleqna,tspec}. Domain-adapted models have also been developed for O-RAN and telecommunications, including ORANSight-2.0 and Tele-LLMs \citep{oransight,telellms}. More recent work considers LLM-based wireless agents and tolerance-aware evaluation of wireless-network tasks \citep{wirelessagent,wirelessbench}. The present study complements these directions by using a common evaluation pipeline across knowledge, interpretation, and simulator-verified control. In particular, the L2 score depends on the measured result of applying a proposed configuration, rather than on a reference text answer alone.

\subsection{Simulation environment}
The network experiments use ns-3.48 with the 5G-LENA NR module (5g-lena-v5.1.y). ns-3 is a discrete-event network simulation framework \citep{ns3}; the 5G-LENA/NR simulation work provides a basis for modelling 5G NR radio-access behaviour in ns-3 \citep{nrE2E,nsoran}. The simulator is used as a controlled experimental environment; the generated measurements are not measurements from a live operator network.

\section{Benchmark Design and Methodology}
\subsection{Overview}
The benchmark is a batch evaluation pipeline. The simulator generates network scenarios and measurement reports; prompts are constructed for each task; models produce answers or configuration proposals; parsers validate the outputs; and a scoring stage computes task-level metrics. For L2, each valid proposal is applied to the task configuration and the resulting scenario is re-simulated.

\begin{figure}[t]
  \centering
  \includegraphics[width=\linewidth]{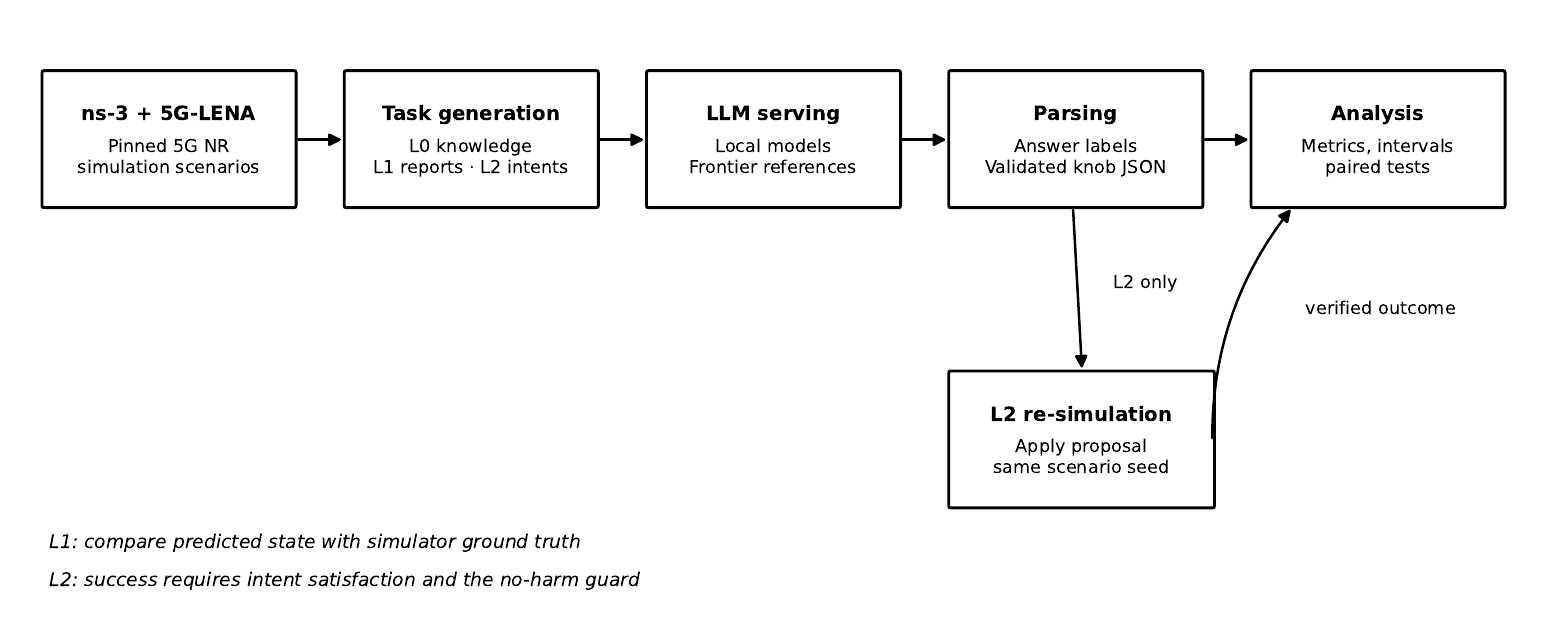}
  \caption{Overview of the three-level benchmark and simulator-verified evaluation pipeline.}
  \label{fig:pipeline}
\end{figure}

\subsection{Simulator and network scenarios}
The simulation uses 2 or 3 gNBs arranged in a row. UEs are placed around their serving gNBs at controlled distances and random bearings. Two traffic slices are represented:
\begin{itemize}
  \item \textbf{URLLC:} mapped to carrier 1 at 28 GHz.
  \item \textbf{eMBB:} mapped to carrier 2 at 28.2 GHz.
\end{itemize}
Downlink constant-bit-rate UDP traffic is generated from a remote host. Traffic begins at 300 ms and the simulation ends at 800 ms, giving a 0.5 s measurement window. The propagation configuration uses a 3GPP UMi street-canyon model with shadowing disabled and a fixed LOS/NLOS state. Beamforming is configured as ideal direct-path beamforming. These assumptions support controlled comparisons but limit the realism of the simulated radio environment.

The simulator exports per-UE measurements including RSRP, RSRQ, strongest-neighbour RSRP, SINR, MCS, BLER, offered traffic, throughput, packet loss, delay, and jitter. Several reported radio fields are simulator-derived proxies. In particular, the reports are KPM-like static measurement snapshots informed by the E2SM-KPM measurement-reporting model \citep{e2kpm}; they are not actual E2SM-KPM messages received over a live E2 interface.

\subsection{Level 0: O-RAN knowledge}
L0 uses 450 multiple-choice questions from the ORAN-Bench-13K dataset \citep{oranbench}, divided equally across three difficulty levels (150 questions per level). Models select an answer from the provided options. The primary metric is exact answer accuracy.

\subsection{Level 1: network-state interpretation}
L1 asks a model to identify one of five network states from a per-UE measurement report:
\begin{itemize}
  \item \texttt{normal}: healthy radio conditions and sufficient capacity.
  \item \texttt{congestion}: offered traffic exceeds available capacity, producing degraded delivery and increased delay or loss.
  \item \texttt{coverage}: weak received power and SINR lead to degraded radio performance.
  \item \texttt{interference}: neighbouring-cell signals are sufficiently strong to degrade SINR and radio performance.
  \item \texttt{slice\_imbalance}: one slice is resource-starved while the other performs well.
\end{itemize}

The main L1 dataset contains 600 items, with 120 items per class. It uses a factorial design across the number of cells, UEs per cell, traffic mix, severity, and replicates. The design balances nuisance variables across classes to reduce the possibility that a model can infer the label from simple scenario metadata rather than the reported KPIs. A visibility screen accepts scenarios only when the intended condition is reflected in the measured symptoms.

Three additional stress sets were constructed: a 96-item borderline set, a 300-item low-fault-prevalence set, and a 60-item combined-cause set. These are supplementary robustness evaluations and are not included in the 600-item main L1 score.

\subsection{Level 2: intent-driven control}
L2 evaluates whether a model can translate an operator objective into configuration changes. Each task supplies a measurement report, the current control configuration, an operator intent, and a protection constraint.

Three intent families are evaluated. This formulation follows the general intent-based networking idea of expressing desired network outcomes at a higher level than individual configuration commands \citep{ibn,rfc9315}:
\begin{itemize}
  \item \textbf{URLLC delay:} reduce mean downlink delay for the URLLC slice to a specified target; protect eMBB.
  \item \textbf{eMBB delivery:} make the eMBB slice deliver a specified fraction of its offered downlink traffic; protect URLLC.
  \item \textbf{SINR coverage:} ensure that at least 90\% of UEs exceed a specified downlink SINR threshold; protect both slices.
\end{itemize}

The no-harm guard requires that the delivered share of each protected slice must not decrease by more than 5 percentage points relative to the unchanged configuration (the no-op baseline).

The available control knobs are:
\begin{itemize}
  \item total transmit power and per-cell power offsets;
  \item bandwidth allocation for the two carriers;
  \item numerology for each carrier;
  \item scheduler selection: Round Robin (RR), Proportional Fair (PF), or Max Rate (MR).
\end{itemize}
Proposals must use known knob names and allowed values. The total bandwidth cannot exceed 120 MHz, and each carrier must retain at least 8 physical resource blocks (PRBs).

\subsubsection{L2 task construction and feasibility screening}
The L2 generator does not retain arbitrary network configurations. For each sampled environment, it first simulates the unchanged configuration. Environments that already satisfy all intent levels are rejected. It then evaluates an oracle candidate set of 49--55 configurations, comprising single-knob sweeps and 30 random multi-knob changes. The no-op configuration is also re-run with traffic start times shifted by $-1$, $+1$, and $+2$ ms to estimate a simulation-noise band.

A task is retained only when the baseline fails the target beyond the estimated noise margin, none of the noise probes meets the target, and at least one candidate satisfies the intent without violating the no-harm guard. The resulting frozen dataset contains 240 tasks, with 60 tasks for each of four environment types: congestion, coverage, interference, and slice imbalance. Thirty-one sampled environments were rejected during this process. The oracle search is a finite feasibility search, not a proof of global optimality.

\subsubsection{L2 scoring}
A model proposal is parsed, merged with the current configuration, checked against the allowed knob schema and constraints, and re-simulated using the same random-number run, UEs, and traffic as the original task. Invalid proposals leave the configuration unchanged and count as failures.

The primary L2 metric is intent success without harm:
\begin{equation}
S_i =
\begin{cases}
1, & \text{if task } i \text{ meets its intent and all guards},\\
0, & \text{otherwise}.
\end{cases}
\end{equation}
The overall success rate is
\begin{equation}
\text{Success Rate} = \frac{1}{N}\sum_{i=1}^{N} S_i.
\end{equation}
A secondary normalized-gain metric measures improvement relative to the no-op and an oracle reference candidate. Because the metric-best candidate may violate a guard, the report distinguishes this legacy gain from gain referenced only to guard-feasible candidates.

\begin{figure}[t]
  \centering
  \includegraphics[width=\linewidth]{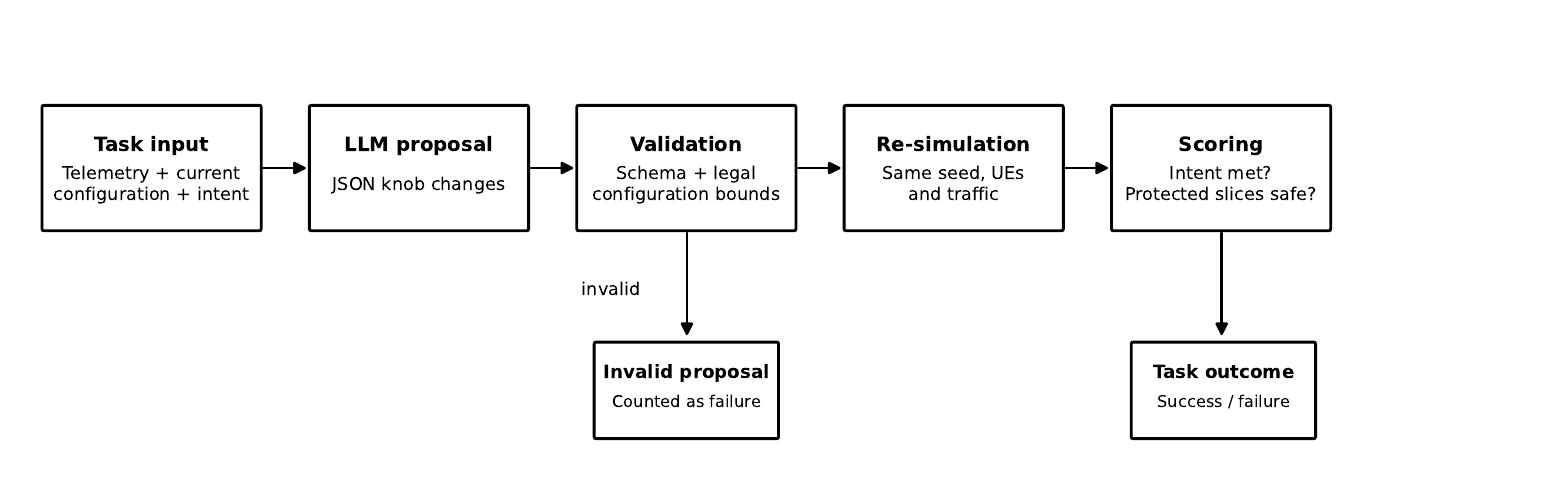}
  \caption{L2 proposal validation and simulator-based outcome scoring.}
  \label{fig:l2flow}
\end{figure}

\subsection{Model evaluation protocol}
Local models are served using llama.cpp \texttt{llama-server} \citep{llamacpp} with one request at a time and greedy decoding (temperature 0, seed 1234). The context length is 8192 tokens for L1 and L2. Output budgets are 8 tokens for L0, 128 for L1, and 1024 for L2. Models use their documented chat templates where available; a validated instruction-format template is used for the Tele-LLM artifacts that do not include one.

The local model artifacts use Q4\_K\_M GGUF quantization. L0 and most L1 inference were run on an Apple M5 host using Metal. Primary L2 inference and remaining L1 runs were performed on a collaborator's NVIDIA GTX 1650 (4 GB) using a frozen GPU worker package. All L2 simulation and scoring were performed on the Mac using the pinned simulator build. Four frontier models were evaluated separately as reference supplements and should not be interpreted as part of the same local-model serving tier.

\subsection{Statistical analysis}
Wilson 95\% confidence intervals are used for binomial proportions such as L0 accuracy and L2 task success \citep{wilson,brownci}. For L1, balanced accuracy is the mean of five class recalls; uncertainty for local-model balanced-accuracy comparisons is estimated using a within-stratum paired bootstrap rather than treating the aggregate balanced-accuracy score as a simple binomial proportion. Paired fine-tune/base comparisons use exact McNemar tests on per-item outcomes \citep{mcnemar}, with Holm correction across the six primary model pairs \citep{holm}. The Tele-Llama-3 pair is treated as a separate exploratory family. Effect uncertainty is also assessed using paired credible intervals and a within-stratum paired bootstrap, building on the bootstrap framework introduced by Efron \citep{efron}. The study uses paired comparisons because each model is evaluated on the same benchmark items.

\section{Results}
\subsection{L0: O-RAN knowledge}
Local models performed best on L0. The strongest local configuration, Qwen2.5-7B-ORANSight, achieved 76.44\% accuracy, followed by Phi-4 14B at 74.89\% and Qwen2.5-7B at 71.56\%. Thirteen of the 19 local configurations exceeded 60\% accuracy. No domain-adapted model was significantly better than its paired base model after the prescribed multiple-comparison correction. Several fine-tunes performed significantly worse than their bases.

\begin{figure}[t]
  \centering
  \includegraphics[width=0.95\linewidth]{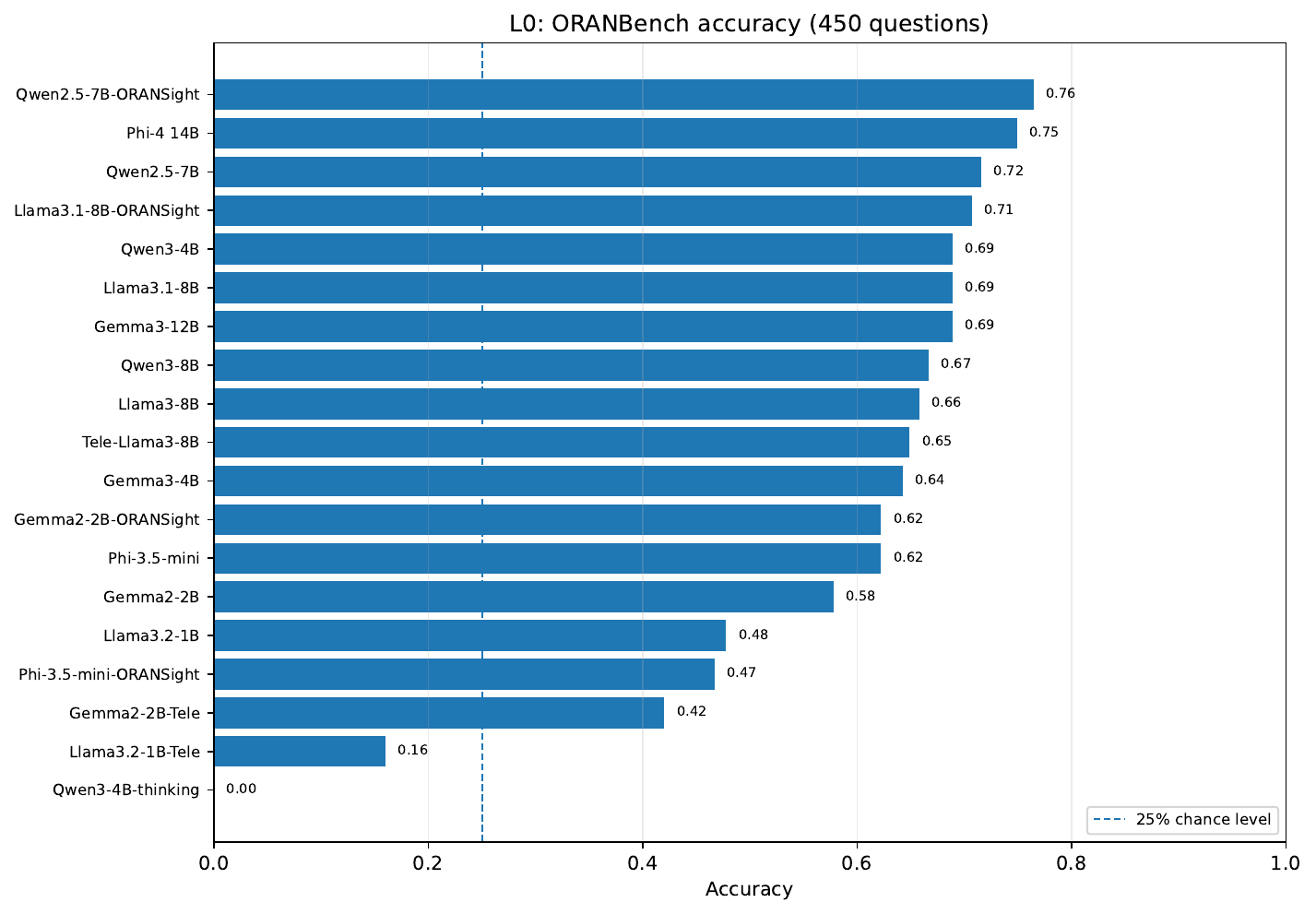}
  \caption{L0 accuracy on 450 ORANBench questions.}
  \label{fig:l0}
\end{figure}

\subsection{L1: network-state interpretation}
The strongest local model was Phi-4 14B, with 48.3\% balanced accuracy on the 600-item main set. Local-model uncertainty is estimated by the within-stratum paired bootstrap in the underlying analysis; the table reports point estimates because the manuscript package does not include the per-model bootstrap endpoints. Qwen2.5-7B achieved 32.3\%, and Llama-3-8B achieved 30.3\%. Eleven of the 18 local configurations in the L1 comparison were at or below the 20\% chance level. Several local models showed severe label collapse, repeatedly predicting one class. None of the 18 local configurations correctly identified an interference item in the main set (interference recall was zero for every local model). Ten local models assigned a single label to at least 96\% of reports, indicating severe prediction collapse.

A KPI-only depth-4 decision-tree reference, evaluated using five-fold stratified cross-validation, achieved 98.83\% balanced accuracy, indicating that the generated KPI reports contain strong signals for the target classes. The four frontier command-line supplements achieved 76.8\%--97.2\% accuracy (equal to balanced accuracy on this class-balanced set); these runs were performed once and did not have fully controllable decoding settings. These results suggest that the task is learnable from the reports, while the evaluated local LLMs often fail to reliably extract and combine the relevant numerical evidence.

\begin{figure}[t]
  \centering
  \includegraphics[width=0.95\linewidth]{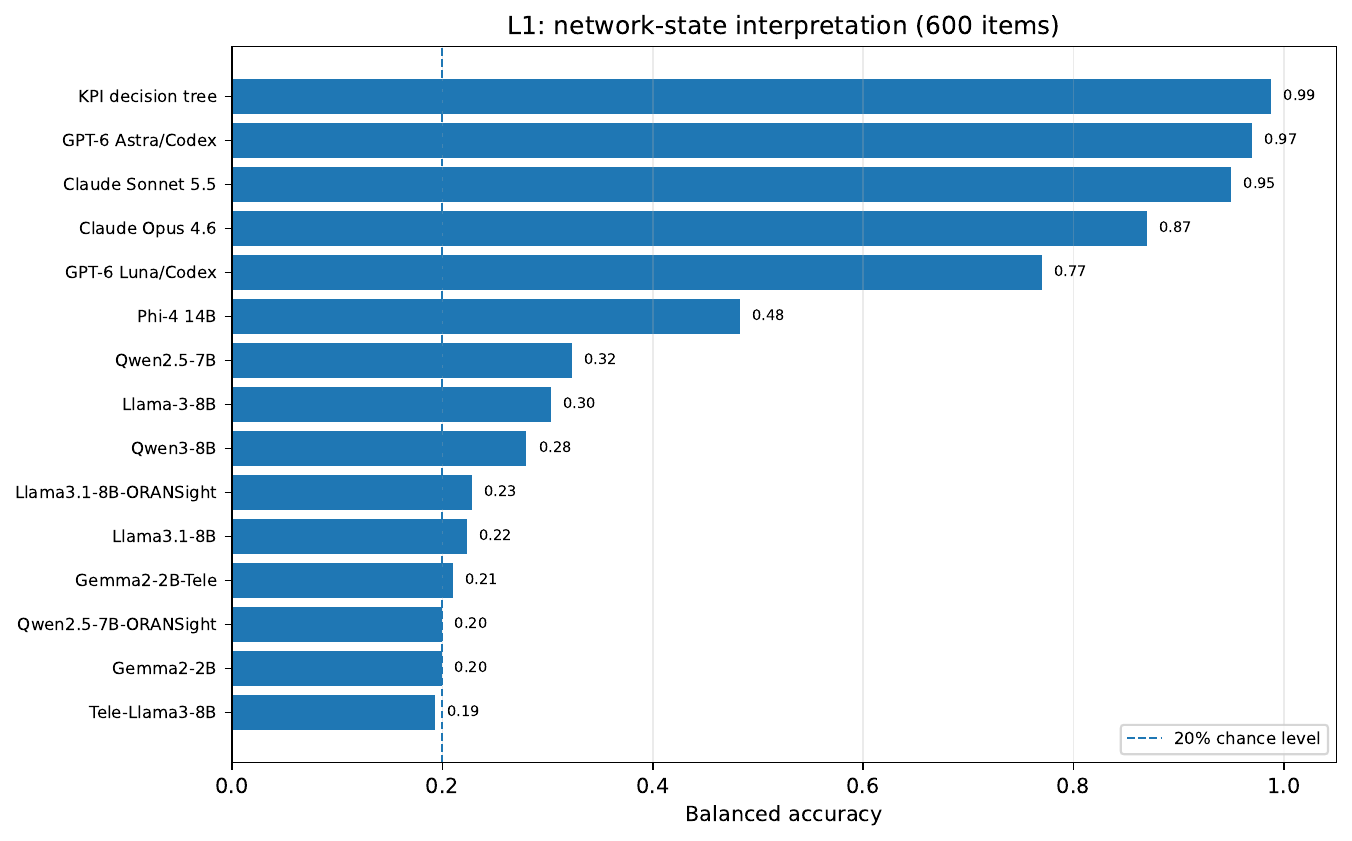}
  \caption{L1 balanced accuracy on 600 balanced network-state interpretation items.}
  \label{fig:l1}
\end{figure}

\begin{table}[!htbp]
\centering
\small
\caption{Selected local-model results on the 600-item L1 main set. Balanced accuracy is the mean recall across the five classes; top-label share is the fraction of reports assigned the most frequently predicted class.}
\label{tab:l1}
\begin{tabular}{lrrrr}
\toprule
Model & Balanced acc. & Macro-F1 & Cohen's $\kappa$ & Top-label share\\
\midrule
Phi-4 14B & 48.3\% & 0.434 & 0.354 & 0.41\\
Qwen2.5-7B & 32.3\% & 0.266 & 0.154 & 0.68\\
Llama-3-8B & 30.3\% & 0.212 & 0.129 & 0.86\\
Qwen3-8B & 28.0\% & 0.185 & 0.100 & 0.92\\
Llama-3.1-8B-ORANSight & 22.8\% & 0.114 & 0.035 & 0.95\\
Llama-3.1-8B & 22.3\% & 0.119 & 0.029 & 0.94\\
\bottomrule
\end{tabular}
\end{table}

\subsection{L2: intent-driven control}
The best local model was Qwen2.5-7B, which achieved 96 successful tasks out of 240 (40.0\%). Gemma2-2B-Tele achieved 30.0\%, Gemma2-2B achieved 25.8\%, and Phi-4 14B achieved 10.0\%. The latest validated results also place Gemma2-2B-ORANSight at 23.8\% (57/240), rather than the earlier 20.4\% figure in a preliminary summary. The two Llama-3.2-1B configurations produced invalid proposals on all tasks and therefore achieved 0\% success. Qwen2.5-7B was the only local model with non-zero success across all eight environment/intent strata.

Invalid proposals were a major source of failure. For example, invalid-output rates ranged from 0\% for Gemma2-2B-Tele to 100\% for both Llama-3.2-1B configurations; Phi-4 14B had a 50.8\% invalid-proposal rate. Common issues included bandwidth totals above the allowed limit, bandwidth values outside the permitted set, and invalid power offsets. Phi-4 14B, despite being the strongest local L1 model, had a 50.8\% invalid-proposal rate on L2. This illustrates that diagnosis performance does not directly imply configuration-control competence.

The four frontier command-line supplements achieved 46.3\%--81.3\% success. They were run once; temperature, seed, and output caps could not be controlled, and the Claude command-line harness exceeded nominal output budgets on a material subset of responses. These results are therefore indicative reference points, not controlled head-to-head comparisons. A uniformly random candidate from the finite oracle candidate set had an expected success rate of 11.9\%. The 100\% feasible-oracle ceiling is a construction property: every retained task had at least one successful candidate in the finite search. It is not a model result and does not establish global optimality.

\begin{figure}[t]
  \centering
  \includegraphics[width=0.95\linewidth]{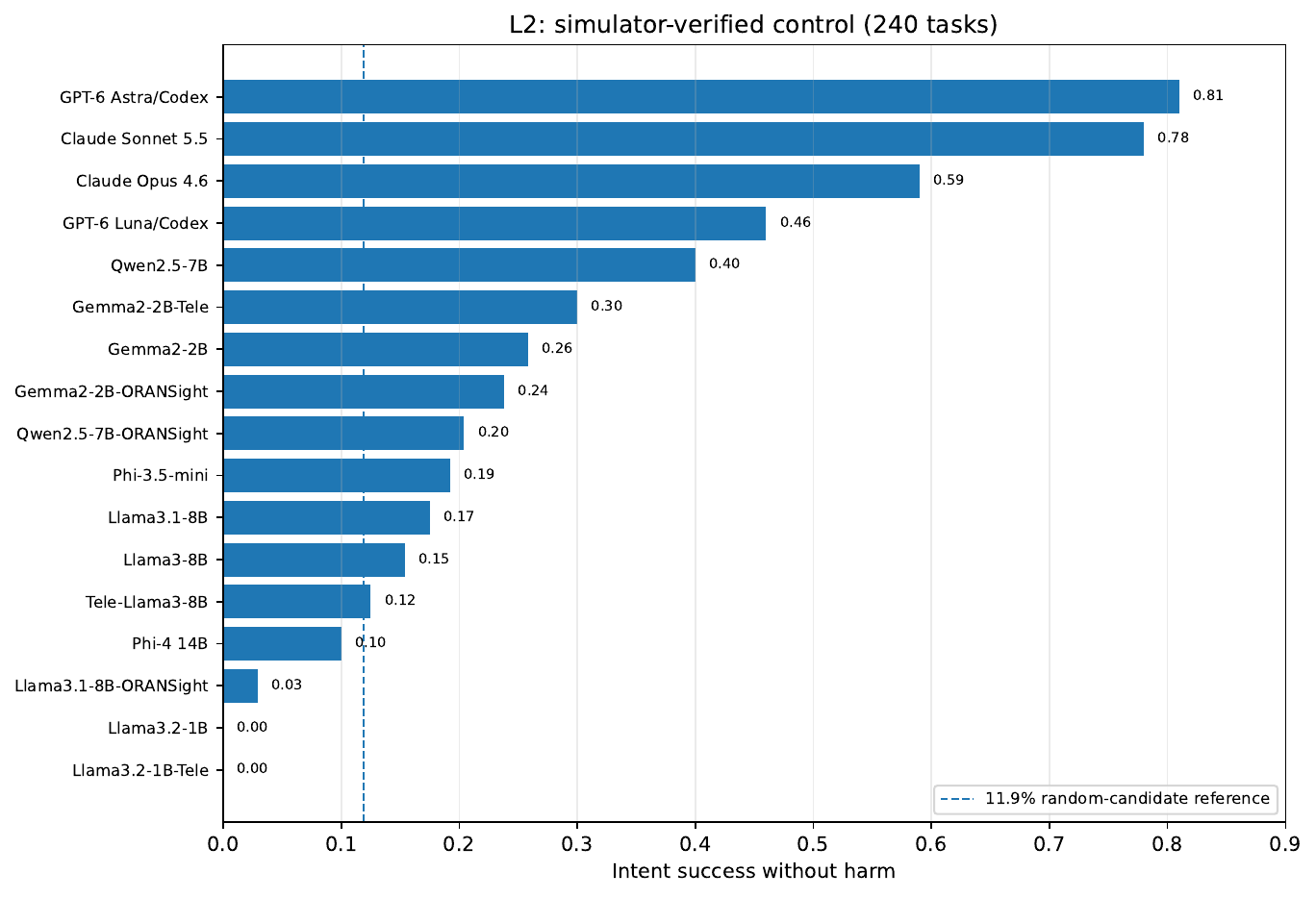}
  \caption{L2 intent success without violating the no-harm guard.}
  \label{fig:l2}
\end{figure}

\begin{table}[!htbp]
\centering
\small
\caption{L2 intent success without harm on 240 tasks. Wilson 95\% confidence intervals are shown for binomial success proportions. Frontier results are supplementary command-line runs, not controlled local-tier comparisons.}
\label{tab:l2}
\begin{tabular}{lrr}
\toprule
Model & Successes / 240 & Success rate (95\% CI)\\
\midrule
\multicolumn{3}{l}{\emph{Local models}}\\
Qwen2.5-7B & 96 & 40.0\% (34.0--46.3)\\
Gemma2-2B-Tele & 72 & 30.0\% (24.6--36.1)\\
Gemma2-2B & 62 & 25.8\% (20.7--31.7)\\
Gemma2-2B-ORANSight & 57 & 23.8\% (18.8--29.5)\\
Qwen2.5-7B-ORANSight & 49 & 20.4\% (15.8--26.0)\\
Phi-3.5-mini & 46 & 19.2\% (14.7--24.6)\\
Llama-3.1-8B & 42 & 17.5\% (13.2--22.8)\\
Llama-3-8B & 37 & 15.4\% (11.4--20.5)\\
Tele-Llama-3-8B & 30 & 12.5\% (8.9--17.3)\\
Phi-4 14B & 24 & 10.0\% (6.8--14.4)\\
Llama-3.1-8B-ORANSight & 7 & 2.9\% (1.4--5.9)\\
Llama-3.2-1B & 0 & 0.0\% (0.0--1.6)\\
Llama-3.2-1B-Tele & 0 & 0.0\% (0.0--1.6)\\
\midrule
\multicolumn{3}{l}{\emph{Frontier supplements}}\\
GPT-6 Astra (Codex) & 195 & 81.3\% (75.8--85.7)\\
Claude Sonnet 5.5 (Claude Code) & 188 & 78.3\% (72.7--83.1)\\
Claude Opus 4.6 (Claude Code) & 141 & 58.8\% (52.4--64.8)\\
GPT-6 Luna (Codex) & 111 & 46.3\% (40.1--52.6)\\
\bottomrule
\end{tabular}
\end{table}

\subsection{Robustness to prompt wording and inference backend}
Three local models were evaluated under repeat runs, CPU-only inference, and prompt paraphrases. Same-host repeat runs changed at most 7 of 600 L1 answers and did not change L2 answers on the fixed 60-task subset. Switching from Metal to CPU changed 11.2\% of Llama-3.2-1B L1 answers and 14.2\% of Qwen2.5-7B L1 answers. Prompt paraphrases changed up to 45\% of L1 answers and up to 73\% of L2 proposals. Thus, repeated execution was largely stable, but prompt wording and inference backend could materially change model outputs.

\section{Discussion}
\subsection{Knowledge does not guarantee operational competence}
The results show a clear performance decline from knowledge questions to network interpretation and control. Strong L0 performance should not be interpreted as evidence that a model is ready to diagnose or control a RAN. L1 requires interpreting multiple correlated numerical measurements, while L2 additionally requires selecting valid configuration changes and balancing competing service objectives.

\subsection{The value of simulator-verified scoring}
L2 evaluates the consequences of a proposed action. A syntactically convincing or technically plausible answer is insufficient if the resulting configuration fails to meet the intent or harms a protected slice. Re-simulation provides an outcome-based measure within the assumptions of the simulator. The feasibility-screened task construction also reduces the risk of scoring a model on tasks for which no known safe solution exists in the candidate search.

\subsection{Domain adaptation}
The evaluated domain-adapted models did not show a consistent advantage over their base models. Some fine-tunes were significantly worse on particular levels. This does not establish that domain adaptation is generally ineffective; it shows that the evaluated adaptations, artifacts, and tasks did not produce a consistent improvement under this protocol.

\subsection{Output validity is part of control capability}
Invalid JSON, unsupported knob values, and constraint violations directly reduce L2 success. In a control pipeline, structured-output reliability is not merely a formatting convenience: it is a prerequisite for safely applying a proposed action. Future systems may benefit from constrained decoding, schema-aware generation, external validators, or an optimization layer that checks proposals before execution. These mechanisms were not evaluated as model enhancements in this study.

\section{Limitations and Threats to Validity}
Several limitations should be considered when interpreting the results:
\begin{itemize}
  \item \textbf{Simulation realism:} the experiments use a controlled ns-3/5G-LENA environment with shadowing disabled, fixed LOS/NLOS state, idealized beamforming, and a short measurement window. Results may not transfer directly to live networks.
  \item \textbf{Measurement semantics:} the per-UE reports are KPM-like static snapshots with simulator-derived proxy fields, not live E2SM-KPM messages or measurements collected from an operational RAN.
  \item \textbf{Control scope:} L2 uses a limited set of configuration knobs and three intent families. It does not implement a live E2SM-RC control path or a production xApp/rApp.
  \item \textbf{Finite oracle search:} the candidate search establishes that at least one successful candidate was found for each retained task; it does not prove that the candidate is globally optimal or that all possible safe solutions were found.
  \item \textbf{Model and hardware coverage:} the model inventory, quantization format, inference runtimes, and hardware tiers constrain the generality of the comparison. Frontier-model runs are supplementary and were not served through the same local runtime.
  \item \textbf{Prompt and backend sensitivity:} the robustness experiments show that some outputs change with prompt wording and inference backend. Rankings separated by small margins should therefore be interpreted cautiously.
\end{itemize}

\section{Conclusion and Future Work}
This paper presented a three-level benchmark for assessing LLM maturity in O-RAN-related tasks. The benchmark moves from O-RAN knowledge questions (L0), to network-state interpretation from simulated per-UE reports (L1), and finally to intent-driven configuration proposals evaluated through simulator re-execution (L2). Local models achieved their strongest results on knowledge questions but showed substantially weaker performance on interpretation and control. The gap between L1 and L2 further demonstrates that identifying a network condition is not equivalent to selecting a safe and effective corrective action.

The main implication is that LLMs intended for network automation should be evaluated using outcome-based tasks with explicit safety constraints, not only domain knowledge or text-based judgments. Future work should expand the scenario space, incorporate more realistic propagation and mobility, validate against real or testbed-generated telemetry, broaden the control-knob and intent space, and investigate constrained generation and external safety filters. A further step is integration with a standards-compliant O-RAN control interface, following validation in a controlled testbed.

\section*{Data and Code Availability}
The benchmark implementation and experimental artifacts are publicly available in the \href{https://github.com/awiskar3/oran-llm-ran-control}{project repository}. The corresponding benchmark dataset is publicly available on \href{https://huggingface.co/datasets/Adhyadesh/Benchmarking-the-Maturity-of-Large-Language-Models-for-ORAN}{Hugging Face}. The repository provides the associated evaluation scripts, configurations, model outputs, and analysis artifacts. Availability of third-party model weights and command-line service outputs is subject to their respective licenses and terms.


\begin{thebibliography}{99}

\bibitem{oranarchitecture}
M. Polese, L. Bonati, S. D'Oro, S. Basagni, and T. Melodia,
``Understanding O-RAN: Architecture, interfaces, algorithms, security, and research challenges,''
\emph{IEEE Communications Surveys \& Tutorials}, vol. 25, no. 2, pp. 1376--1411, 2023.
doi: 10.1109/COMST.2023.3239220.

\bibitem{oranlearning}
L. Bonati, S. D'Oro, M. Polese, S. Basagni, and T. Melodia,
``Intelligence and learning in O-RAN for data-driven NextG cellular networks,''
\emph{IEEE Communications Magazine}, vol. 59, no. 10, pp. 21--27, 2021.
doi: 10.1109/MCOM.101.2001120.

\bibitem{llmxapp}
X. Wu, J. Farooq, Y. Wang, and J. Chen,
``LLM-xApp: A large language model empowered radio resource management xApp for 5G O-RAN,''
in \emph{Proceedings of the 2025 Workshop on Security and Privacy of Next-Generation Networks (FutureG)}, 2025.
doi: 10.14722/futureg.2025.23057.

\bibitem{intentllm}
F. A. Bimo, M. A. C. Galdon, C.-K. Lai, R.-G. Cheng, and E. K. P. Chong,
``Intent-based network for RAN management with large language models,'' 2025.
\url{https://arxiv.org/abs/2507.14230}.

\bibitem{llmhric}
L. Bao, S. Yun, J. Lee, and T. Q. S. Quek,
``LLM-hRIC: LLM-empowered hierarchical RAN intelligent control for O-RAN,''
\emph{IEEE Communications Magazine}, vol. 64, no. 10, pp. 90--96, 2026.
doi: 10.1109/MCOM.001.2500315.

\bibitem{ibn}
A. Leivadeas and M. Falkner,
``A survey on intent-based networking,''
\emph{IEEE Communications Surveys \& Tutorials}, vol. 25, no. 1, pp. 625--655, 2023.
doi: 10.1109/COMST.2022.3215919.

\bibitem{rfc9315}
A. Clemm, L. Ciavaglia, L. Z. Granville, and J. Tantsura,
``Intent-based networking -- concepts and definitions,'' RFC 9315, Internet Research Task Force, 2022.
\url{https://www.rfc-editor.org/rfc/rfc9315}.

\bibitem{oranbench}
P. Gajjar and V. K. Shah,
``ORAN-Bench-13K: An open source benchmark for assessing LLMs in open radio access networks,''
in \emph{2025 IEEE 22nd Consumer Communications \& Networking Conference (CCNC)}, pp. 1--4, 2025.
doi: 10.1109/CCNC54725.2025.10975994.

\bibitem{teleqna}
A. Maatouk, F. Ayed, N. Piovesan, A. De Domenico, M. Debbah, and Z.-Q. Luo,
``TeleQnA: A benchmark dataset to assess large language models telecommunications knowledge,''
\emph{IEEE Network}, vol. 40, no. 2, pp. 253--260, 2026.
doi: 10.1109/MNET.2025.3576035.

\bibitem{tspec}
R. Nikbakht, M. Benzaghta, and G. Geraci,
``TSpec-LLM: An open-source dataset for LLM understanding of 3GPP specifications,'' 2024.
\url{https://arxiv.org/abs/2406.01768}.

\bibitem{oransight}
P. Gajjar and V. K. Shah,
``ORANSight-2.0: Foundational LLMs for O-RAN,''
\emph{IEEE Transactions on Machine Learning in Communications and Networking}, vol. 3, pp. 903--920, 2025.
doi: 10.1109/TMLCN.2025.3592658.

\bibitem{telellms}
A. Maatouk, K. C. Ampudia, R. Ying, and L. Tassiulas,
``Tele-LLMs: A series of specialized large language models for telecommunications,''
\emph{IEEE Access}, vol. 14, pp. 86424--86441, 2026.
doi: 10.1109/ACCESS.2026.3698683.

\bibitem{wirelessagent}
J. Tong, J. Shao, Q. Wu, W. Guo, Z. Li, Z. Lin, and J. Zhang,
``WirelessAgent: Large language model agents for intelligent wireless networks,'' 2024.
\url{https://arxiv.org/abs/2409.07964}.

\bibitem{wirelessbench}
J. Tong, F. Liu, L. Xv, S. Lu, K. Li, Y. Zhang, Y. Song, Z. Xue, and J. Zhang,
``WirelessBench: A tolerance-aware LLM agent benchmark for wireless network intelligence,'' 2026.
\url{https://arxiv.org/abs/2603.21251}.

\bibitem{ns3}
G. F. Riley and T. R. Henderson,
``The ns-3 network simulator,''
in \emph{Modeling and Tools for Network Simulation}. Springer, 2010, pp. 15--34.
doi: 10.1007/978-3-642-12331-3\_2.

\bibitem{nrE2E}
N. Patriciello, S. Lag\'en, B. Bojovi\'c, and L. Giupponi,
``An E2E simulator for 5G NR networks,''
\emph{Simulation Modelling Practice and Theory}, vol. 96, article 101933, 2019.
doi: 10.1016/j.simpat.2019.101933.

\bibitem{nsoran}
A. Lacava, M. Bordin, M. Polese, R. Sivaraj, T. Zugno, F. Cuomo, and T. Melodia,
``ns-O-RAN: Simulating O-RAN 5G systems in ns-3,''
in \emph{Proceedings of the 2023 Workshop on ns-3 (WNS3)}, pp. 35--44, 2023.
doi: 10.1145/3592149.3592161.

\bibitem{e2kpm}
O-RAN Alliance WG3,
``O-RAN near-real-time RAN intelligent controller E2 service model (E2SM) KPM,''
O-RAN Alliance Technical Specification O-RAN.WG3.E2SM-KPM, v2.02, 2022.
\url{https://specifications.o-ran.org/specifications}.

\bibitem{llamacpp}
G. Gerganov and ggml-org contributors,
``llama.cpp: LLM inference in C/C++,'' software repository.
\url{https://github.com/ggml-org/llama.cpp}.

\bibitem{wilson}
E. B. Wilson,
``Probable inference, the law of succession, and statistical inference,''
\emph{Journal of the American Statistical Association}, vol. 22, no. 158, pp. 209--212, 1927.
doi: 10.1080/01621459.1927.10502953.

\bibitem{brownci}
L. D. Brown, T. T. Cai, and A. DasGupta,
``Interval estimation for a binomial proportion,''
\emph{Statistical Science}, vol. 16, no. 2, pp. 101--133, 2001.
doi: 10.1214/ss/1009213286.

\bibitem{mcnemar}
Q. McNemar,
``Note on the sampling error of the difference between correlated proportions or percentages,''
\emph{Psychometrika}, vol. 12, no. 2, pp. 153--157, 1947.
doi: 10.1007/BF02295996.

\bibitem{holm}
S. Holm,
``A simple sequentially rejective multiple test procedure,''
\emph{Scandinavian Journal of Statistics}, vol. 6, no. 2, pp. 65--70, 1979.

\bibitem{efron}
B. Efron,
``Bootstrap methods: Another look at the jackknife,''
\emph{The Annals of Statistics}, vol. 7, no. 1, pp. 1--26, 1979.
doi: 10.1214/aos/1176344552.

\bibitem{telecomsurvey}
H. Zhou, C. Hu, Y. Yuan, et al.,
``Large language model (LLM) for telecommunications: A comprehensive survey on principles, key techniques, and opportunities,''
\emph{IEEE Communications Surveys \& Tutorials}, vol. 27, no. 3, pp. 1955--2005, 2025.
doi: 10.1109/COMST.2024.3465447.

\end{thebibliography}
\end{document}